\documentclass[11pt,letterpaper]{article}
\usepackage[margin=1in]{geometry}
\usepackage[T1]{fontenc}
\usepackage{lmodern}
\usepackage{latexsym,graphicx}
\usepackage{amsmath,amssymb,amsfonts,amsthm,mathtools}
\usepackage{array,booktabs,enumitem,tikz,algorithm,algorithmicx}
\usepackage[noend]{algpseudocode}
\usetikzlibrary{arrows.meta,positioning,calc,fit,backgrounds}
\usepackage{caption}
\usepackage{setspace,titlesec,tcolorbox}
\usepackage[backend=bibtex,style=alphabetic,natbib=true,maxcitenames=999,
  maxbibnames=999]{biblatex}
\usepackage[colorlinks=true,linkcolor=blue,urlcolor=blue]{hyperref}
\usepackage[nameinlink,noabbrev]{cleveref}
\usepackage{csquotes}
\usepackage{mathtools}
\usepackage{enumitem}
\makeatletter
\providecommand{\theHALG@line}{\thealgorithm.\arabic{ALG@line}}
\makeatother

\Crefname{claim}{Claim}{Claims}
\Crefformat{equation}{#2(#1)#3}

\newlist{steps}{enumerate}{1}
\setlist[steps]{label=\arabic*., ref=\arabic*}
\crefname{stepsi}{step}{steps}
\Crefname{stepsi}{Step}{Steps}

\numberwithin{figure}{section}
\newtheorem{theorem}{Theorem}
\newtheorem{lemma}{Lemma}
\newtheorem{claim}{Claim}

\newtheorem{proposition}{Proposition}

\theoremstyle{definition}

\renewcommand{\textsc}[1]{{\textup{\scshape#1}}}
\titleformat{\paragraph}[runin]
  {\normalfont\normalsize\bfseries}{}{0pt}{}
\titlespacing*{\paragraph}{0pt}{1.5ex}{1em}

\definecolor{mygreen}{RGB}{10,110,230}
\definecolor{myred}{RGB}{10,110,230}
\hypersetup{
 hypertexnames=false,
 colorlinks=true,
 citecolor=mygreen,
 linkcolor=myred,
 urlcolor=myred,
 pdftitle={Optimal Generalized Sorting},
 pdfauthor={Soheil Behnezhad and Shane Ferrante},
 pdfsubject={Randomized query complexity of generalized sorting}
}

\newcommand{\E}{\mathbb E}

\newcommand{\tO}{\widetilde O}

\newcommand{\Refine}{\mathsf{Refine}}
\newcommand{\mc}[1]{\mathcal{#1}}

\newcommand{\elig}{V_{\mathsf{Elig}}}

\newcommand{\jstar}{J_{\mathsf{star}}}
\newcommand{\jquota}{J_{\mathsf{quota}}}
\newcommand{\cov}{\mathcal{C}}
\newcommand{\jscreen}{J_{\mathsf{screen}}}

\newcommand{\PredictionSort}{\mathsf{PredictionSort}}

\definecolor{queryblue}{RGB}{31,102,157}
\definecolor{truthgreen}{RGB}{26,115,77}
\definecolor{errorred}{RGB}{174,52,43}
\definecolor{defergold}{RGB}{157,104,22}
\tikzset{vertex/.style={circle,draw=black!75,fill=white,minimum size=7mm,inner sep=1pt},
edge/.style={draw=black!65,line width=.8pt},
query/.style={-{Stealth[length=2mm]},draw=queryblue,line width=1.1pt},
truth/.style={-{Stealth[length=2mm]},draw=truthgreen,line width=1.1pt,dashed},
wrong/.style={-{Stealth[length=2mm]},draw=errorred,line width=1.2pt},
flow/.style={-{Stealth[length=2mm]},draw=black!65,line width=.7pt},
box/.style={draw=black!55,rounded corners=2pt,fill=black!2,align=center,
             inner sep=6pt,font=\small}}
\allowdisplaybreaks[1]
\title{\textbf{Optimal Generalized Sorting in Polynomial Time}}
\author{Soheil Behnezhad\thanks{Supported in part by NSF CAREER Award CCF 2442812, a Sloan Fellowship, and a Google Research Award.}\\{\em Northeastern University} \and Shane Ferrante\footnotemark[1]\\{\em Northeastern University}}
\date{December 16, 2026}
\AtBeginBibliography{\small\raggedright\setlength{\parskip}{0pt}\setlength{\bibitemsep}{3pt}}
\begin{document}
\maketitle
\thispagestyle{empty}

\begin{abstract}
\setlength{\parskip}{0.2cm}
In \emph{generalized sorting}, only certain pairs of elements may be compared. Equivalently, we are given an $n$-vertex graph \(G=(V,E)\); the vertices are the elements to be sorted, and an edge permits a comparison of its endpoints. Every consecutive pair in the hidden order is joined by an edge. The goal is to sort \(V\) using as few adaptive edge queries as possible.

For the complete graph this is ordinary sorting, whose query complexity is \(\Theta(n\log n)\). In general graphs, Huang, Kannan, and Khanna [FOCS~2011] gave a polynomial time algorithm using \(\tO(n^{3/2})\) queries improved later by Kuszmaul and Narayanan [FOCS~2021] to \(\tO(\sqrt{mn})\). The authors improved this to \(\tO(n^{4/3})\) recently. Independently, Khanna, Putterman, and Song obtained a query bound of \(O(n\log^4 n)\) via an exponential-time algorithm.

In this paper, we give a polynomial-time algorithm that recovers the hidden order using \(O(n\log n)\) expected queries. The bound is optimal even for complete graphs.
\end{abstract}

\clearpage
\pagenumbering{arabic}
\section{Introduction}

We study the {\em generalized sorting} problem, which generalizes standard comparison-based sorting by {\em prohibiting} some comparisons. Equivalently, let \(G=(V,E)\) be a known simple undirected graph on \(n\) vertices. The vertices have an unknown strict total order \(\prec\). A query on an edge \(\{u,v\}\in E\) reveals whether \(u\prec v\) or \(v\prec u\). Every consecutive pair in the hidden order is an edge of \(G\). The goal is to recover the entire order using as few allowed queries as possible.

\paragraph{Prior work.} If $G$ is the complete graph, then generalized sorting becomes equivalent to traditional comparison-based sorting. In this case, $\Theta(n \log n)$ queries are sufficient and necessary. If $G$ is the complete bipartite graph, the problem is equivalent to the {\em nuts-and-bolts matching} problem. For this variant, too, a long line of work eventually achieved the optimal query complexity of $\Theta(n \log n)$~\cite{Rawlins,ABFKNO,BF,Bradford,ABF,KMSjournal}. For general $G$, the situation is much more complicated. The trivial bound is to query all $O(n^2)$ edges. Huang, Kannan, and Khanna~\cite{HKK} were the first to break this via a randomized polynomial-time algorithm using \(\tO(n^{3/2})\) queries on arbitrary graphs. Writing \(m=|E|\), Kuszmaul and Narayanan~\cite{KN}---building on the work of \citet{LRSZ}---obtained \(\tO(\sqrt{mn})\) queries also in polynomial time. This improves the bound on sparse graphs and gives the same \(\tO(n^{3/2})\) bound when \(m=\Theta(n^2)\).

In an earlier recent work~\cite{BF26}, the authors obtained a polynomial-time algorithm that uses \(O(n^{4/3}\log^{4/3} n)\) queries and succeeds with probability at least \(1-1/n\). Independently, Khanna, Putterman, and Song~\cite{KPS} showed that the number of queries could be improved to \(O(n\log^4 n)\) via an exponential-time algorithm.

\paragraph{Our contribution.} In this paper, we prove the following theorem.

\begin{tcolorbox}
\begin{theorem}\label{thm:main}
Generalized sorting admits a randomized polynomial-time algorithm that makes $O(n \log n)$ expected queries and succeeds on every input.
\end{theorem}
\end{tcolorbox}

The bound is tight even when \(G\) is complete, as it is a classical result that there is no ordinary sorting algorithm faster than $O(n \log n)$. \Cref{thm:main}, including the polynomial running-time bound and the expected $O(n\log n)$ query bound, has been
\href{https://github.com/shaneferrante/generalized-sorting}{formalized in Lean~4}. In fact, we formalize a slightly stronger claim that we can achieve $O(n \log n)$ queries with high probability on all inputs.

\paragraph{Further related work:}
Generalized sorting builds on earlier work on restricted comparisons and
nonuniform comparison costs. \citet{CFGKRS} first introduced the
priced-information framework, evaluating query strategies against the
cost of a cheapest certificate. Within this framework, \citet{GK} studied sorting and selection with structured comparison
costs, and \citet{KK} studied selection with monotone
comparison costs.

Another related line of work studies monotonicity testing, including
whether an array of numbers is sorted or far from sorted, using few
queries. Each query reveals an array entry, and the distance to sortedness
is the minimum fraction of entries that must be changed to make the array
nondecreasing. Sortedness testing, tolerant testing, and extensions to
partially ordered domains have been studied extensively; see,
e.g.,~\cite{EKKRV,FLNRRS,Fischer,ACCL,PRR,SSdistance,RaskhodnikovaSurvey,Belovs,RonSurvey,Yoshida}
and the references therein.

\section{Technical Overview}

We start with a high-level conceptual description of the algorithm. The idea is that we start by using a few queries to make a coarse prediction of the edge directions in $G$. Then, we repeatedly remove regions of $G$ that contain a higher concentration of incorrectly predicted edges and re-make their predictions. Eventually, we will have a prediction with very few errors, and we use the $\PredictionSort$ algorithm of \cite{LRSZ} to fix our prediction and obtain the true order.

Before we describe the backbone of the algorithm, which we call the \emph{error cover protocol}, we start with some terminology and assumptions we can make without loss of generality.

After making some predictions $P$, we can convert the graph, or some set of edges $F$ within it, into what we call the \emph{canonical bipartite representation} of $F$. This graph is bipartite, all predictions go from left to right, and no vertex has maximum degree much larger than the average degree. We then operate the bulk of our algorithm on this \emph{canonical bipartite representation}. In this representation, all \emph{bad} (incorrectly predicted) edges have true direction from right to left, and all \emph{good} (correctly predicted) edges have true direction from left to right. 

Next, we describe the \emph{error cover protocol}. The algorithm is an adaptation of the \emph{error isolation protocol} from \cite{KPS}. The overall goal of both algorithms is to take a set of predictions on edges in the graph and partition them into two sets which we call the \emph{peeled} edges and the \emph{deferred edges}. The goal is to peel as many \emph{bad} edges as possible, while peeling only a small number in total, and using few queries. For example, in the original error isolation protocol from \cite{KPS}, given a set of $f$ edges, they peeled at most $O(f/\log n)$ of them, but the peel contained at least $3/4$ of the errors in expectation, and used $O(n\log^2n)$ queries. Recursing $\Theta(\log n)$ times on the \emph{deferred} set brought the total number of errors down to $O(n)$, while keeping only a constant fraction peeled. Then, performing another $\Theta(\log n)$ rounds of that, recursing on the peeled edges this time, used $O(n\log^4 n)$ queries to obtain a prediction with $O(n\log n)$ errors. 

The general idea of our algorithm is similar, but we need to improve it to shave off the three log factors needed to achieve the final bound, as well as improve it to polynomial time. We highlight three main changes that help us achieve this and describe them at a high level.

\paragraph{Cheaper coarse prediction}
The way edge predictions are made in both \cite{KPS} and our paper is by simply querying some number of edges and picking any permutation that is consistent with those queries. A simple analysis involving Chernoff and a union bound shows that  $O(n\log^{k+1} n)$ queries are needed to get a prediction with $O(m/\log^k n)$ errors. Because of this, we need $O(n\log n)$ queries to just get a constant-factor approximation. However, it turns out that $O(n)$ queries suffice to get a prediction with only $\epsilon m$ errors using an argument involving VC dimension which we describe in \Cref{lem:coarse-predictor}.

\paragraph{A pair of calls to the error cover protocol}
The most common way the error cover protocol misses peeling an error is if there is a single vertex that has a disproportionately large number of bad edges in its neighborhood. Because of this, we introduce the concept of \emph{eligibility}, where a vertex is only eligible if it has few bad neighbors. Then, we focus primarily on peeling edges around eligible vertices and only count these eligible errors left behind. After this, since the graph is bipartite and all predictions go from left to right, we just flip the graph and all predictions and run the error cover protocol again. Then, we show that for every left vertex that is ineligible in the second search, the majority of these edges that were missed must have already been eligible in the first pass. This means that upper-bounding the number of missed errors on eligible vertices is actually enough to upper-bound the total number of errors missed overall, up to a constant factor.

\paragraph{Covering many errors from a small amount of information}
One technical change that improves our algorithm's efficiency is to represent the peeled edges from a relatively small amount of information. At a high level, we sample many edges uniformly at random, take the right vertices of all sampled bad edges, and call them \emph{candidates}. Then, use these candidates to build a set $J$ of edges that will get peeled. Peeling all neighbors of these candidates will immediately peel all bad sampled edges, so we call these peeled edges a \emph{cover}, because we are at least covering the bad edges that were sampled. However, we want to find a way to peel these same edges using less information. The way we do this is to search through these \emph{candidate} right vertices to form a smaller set $S$. We then do a second pass over $S$ to determine which edges to put into our cover $J$ carefully so that we still end up covering all sampled bad edges, while also being fully reproducible with only an amount of information proportional to the size of $S$. By doing this, we decouple the randomness of the original sampling of bad edges from the edges we peel, but we still end up peeling all sampled bad edges. Since the sample is completely random and the peel is small, there is a very small chance that every sampled bad edge will end up in a given cover, unless that cover contains the vast majority of all bad edges. Furthermore, since the cover is based on only a small amount of information, we can do a union bound over the relatively small number of possibilities for the contents of this information.
\section{Proof Outline}

In this section, we give an outline of our proof and a description of the major lemmas and subroutines along with how they fit together. 

\begin{figure}[h]
\centering
\begin{tikzpicture}[x=1.2cm,y=1.20cm,every node/.style={font=\small,align=center},box/.append style={minimum width=4cm},arr/.style={flow}]
\node[box] (main) at (0,0) {Generalized sorting\\\(O(n\log n)\) expected queries};
\node[box] (pred) at (-3,-1.3) {Predict all edge directions\\\(O(n\log n)\) expected mistakes};
\node[box] (rep) at (3,-1.3) {\cite{LRSZ}. Prediction sort\\recover the hidden order};
\node[box] (dense) at (-3,-2.7) {\Cref{lem:dense-predictor}. Dense predictor\\\(\E|F'|\le f/2^B\)};
\node[box] (partial) at (3,-2.7) {\Cref{lem:partial-predictor}. Partial predictor\\\(\E|F'|\le f/4\)};
\node[box] (refine) at (-3,-4.15) {\Cref{lem:sparse-partition}. Small-quota partition};
\node[box] (ordinary) at (3,-4.15) {\Cref{lem:coarse-predictor}. Coarse predictor + \\ \Cref{lem:ordinary-partition}. Ordinary partition};
\node[box] (search) at (0,-5.4) {\Cref{lem:error-cover-main}. Error cover protocol};
\draw[arr] (main.south west)--(pred.north);
\draw[arr] (main.south east)--(rep.north);
\draw[arr] (pred.south)--(dense.north);
\draw[arr] (pred.south east)--(partial.north west);
\draw[arr] (dense.east)--(partial.west);
\draw[arr] (dense.south)--(refine.north);
\draw[arr] (partial)--(ordinary);\draw[arr] (refine)--(search);\draw[arr] (ordinary)--(search);
\end{tikzpicture}
\caption{Call graph for the expected query bound. The dense predictor first calls the partial predictor and then refines its prediction. We call the partial predictor again in the finishing phases, query the last pending edges directly, and apply prediction sort.}\label{fig:outline}
\end{figure}
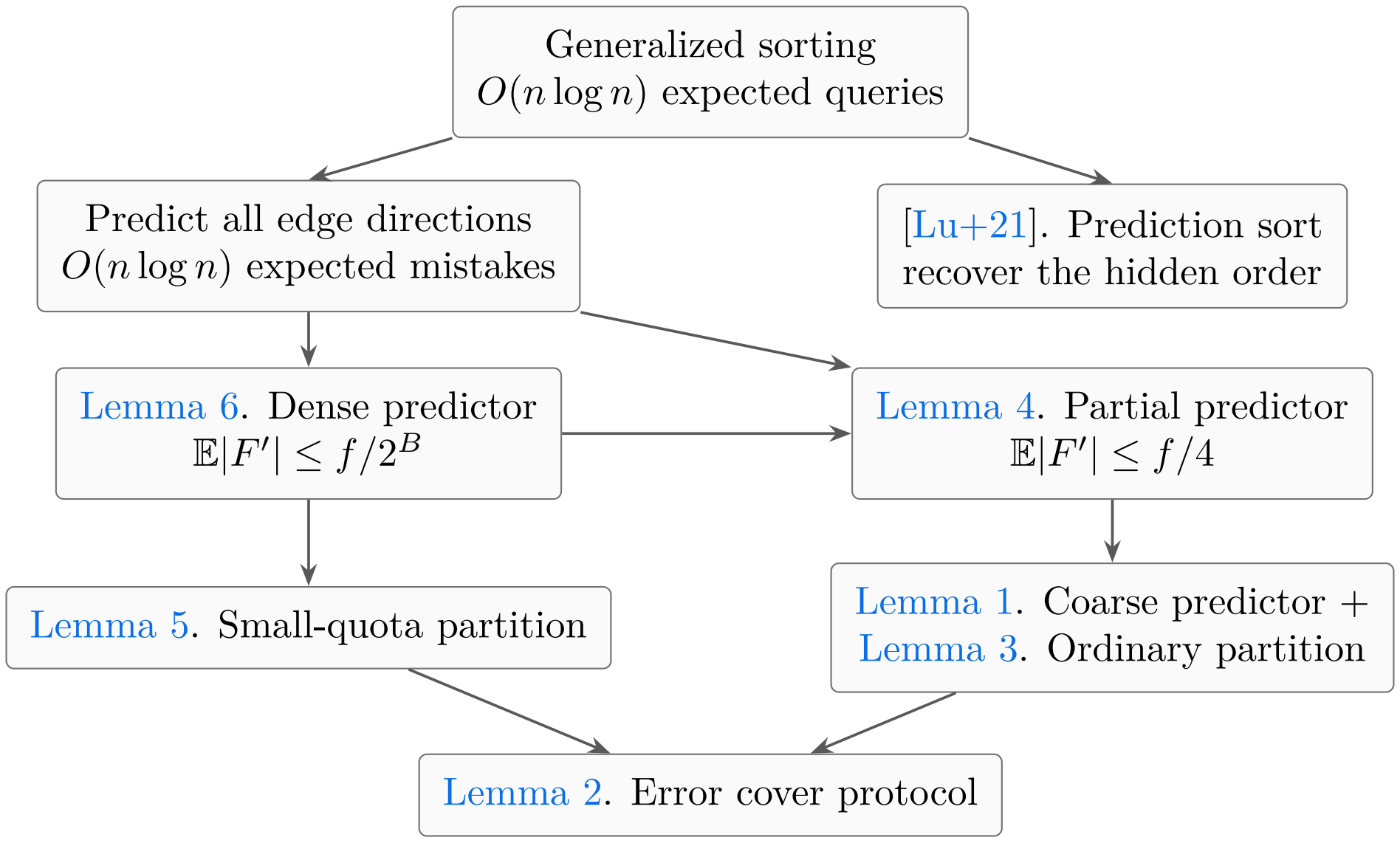

First is the coarse predictor, which is used to give us our initial predictions of edge directions. 

\begin{lemma}[Coarse Predictor]\label{lem:coarse-predictor}
    For any $0 < \epsilon < 1$, given a graph $G = (V,E)$ and a set of edges $H \subseteq E$, there is a polynomial-time algorithm spending $O_\epsilon(n)$ queries and returning an ordering $\sigma$ over $V$ such that, with failure probability $O(n^{-6})$, the number of incorrectly predicted edge directions implied by $\sigma$ in $H$ is at most $\epsilon|H|$.
\end{lemma}

Conceptually, each of the other lemmas and subroutines presented in the algorithm does the same thing. Given a set of edges $F$, split this set into a set of \emph{peeled} edges which is small in comparison to $F$ and contains a higher concentration of the errors, and a set of \emph{deferred} edges which contains the majority of the edges, but with few errors.

As a note on naming convention, we refer to an algorithm as a \emph{predictor} if it is just given a set of edges as its input, and predicts the direction of those edges before partitioning them into \emph{peeled} and \emph{deferred} sets. Examples include the dense predictor (\Cref{lem:dense-predictor}), partial predictor (\Cref{lem:partial-predictor}), and coarse predictor (\Cref{lem:coarse-predictor}). By contrast, an algorithm is referred to as a \emph{partition} if it is already given a set of predictions and those predictions have been split into their \emph{canonical bipartite representation}. Examples of this include the ordinary partition (\Cref{lem:ordinary-partition}) and the small-quota partition (\Cref{lem:sparse-partition}). The last algorithm, the \emph{error cover protocol} (\Cref{lem:error-cover-main}), is fundamentally a \emph{partition} algorithm under this convention, but it gets its own name to illustrate its similarity to the \emph{error isolation protocol} of \cite{KPS}.

Out of these conceptually similar lemmas, we describe the \emph{error cover protocol} first. The guarantees of the lemma are difficult to state simply while keeping the generality needed in the remainder of the proof, but we state the full lemma here regardless.

\begin{lemma}[Error Cover Protocol]\label{lem:error-cover-main}
    Let $G$ be a bipartite graph $(L,R,H)$ with $|L|,|R| \leq 2n$, a prediction $P$ for all edges going from left to right and containing $w$ errors, and max degree at most $D$. We also fix a set of \enquote{eligible} right vertices $\elig \subseteq R$ (determined via \Cref{lem:eligible} lazily at runtime), and three parameters $t, s, p$ with $0 \leq w(v) \leq s \leq t \leq D$ for all $v \in \elig$ and $1/n \leq p \leq 1$.

    There is an algorithm we call the \emph{error cover protocol} that outputs a set $S \subseteq \elig$ and a cover $J \subseteq H$ with size at most $2nD/t+4nt$ where the expected number of mistakes outside of $J$ on edges adjacent to eligible vertices is 
    \[
    \E[w_{\mathsf{elig}}(H\setminus J)] \leq O\!\left(\frac{nD}{tp}\log \left(\frac{tp}{nD}\cdot w_{\mathsf{elig}}(H)\right)\right).
    \]
    Furthermore, the expected query cost is
    \[
    O\! \left(n + \frac{p^2sw}{D} + \frac{pw \log n}{s}\right).
    \]
\end{lemma}

For some intuition on how the parameters interact, the first call to the error cover protocol will have $s = t = O(D) = O(m/n)$, and $p = O(1/\sqrt{D})$. Since $w \leq m$, this will \emph{peel} a set of at most a constant fraction of the size of $F$, with $O(n)$ queries\footnote{if $D = \Omega(\log^2n)$} and will leave behind at most $O(n\sqrt{D}\log n)$ mistakes adjacent to \emph{eligible} vertices.

Next is the \emph{ordinary partition}, which works by first screening to peel edges adjacent to vertices with a large concentration of bad edges, then calling the error cover protocol twice. This lemma still contains the parameter $p$ which determines the tradeoff between the number of queries used and the number of errors that were \emph{deferred}.

To see what this algorithm does, assume that we know the number of errors in our prediction for $F$ is at most $w \leq nd^a$ for $0 < a < 1$ and $d = \Omega(\log^2n)$, then we can set $p = 1/\sqrt{d^a}$ and \Cref{lem:ordinary-partition} uses $O(n)$ queries, peels at most a constant factor of the edges, and leaves behind at most $O(nd^{a/2}\log n)$ errors. 

\begin{lemma}[Ordinary Partition]\label{lem:ordinary-partition}
    Given a bipartite graph $G = (L, R, H)$ with $|L|,|R| \leq 2n$, maximum degree $D \geq C\log n$, predicted edge directions $P$ going from left to right, $w$ incorrect predictions, and a parameter $1/n \leq p \leq 1$. There is an algorithm we refer to as an \emph{ordinary partition} that returns a subset of \emph{peeled} edges $J \subseteq H$ such that
    \[
    \begin{aligned}
        \E[|J|] &\leq nD/32 + O(w), \\
        \E[w(H\setminus J)] &\leq O\!\left(\frac{n}{p} \log D \right),
    \end{aligned}
    \]
    and runs in at most $O(n + p^2w+(pw/D) \log n)$ queries in expectation.
\end{lemma}

Then, we can repeat the ordinary partition three times to obtain the \emph{partial predictor}. This is effectively a cleaned-up version of \Cref{lem:ordinary-partition} that handles the overhead of calling the coarse predictor to get an initial set of predictions, making the \emph{canonical bipartite representation} of those predicted edges, and calling the ordinary partition three times with increasing values of $p$ each time. Also, there is nothing special about calling the ordinary partition three times. It is just the smallest number that gives us the guarantees needed for the remainder of the proof. In principle, we could recurse any constant number of times and get a better prediction, but it would take $O(\log \log n)$ steps to get down to $O(n\operatorname{polylog} n)$ errors, at which point we would peel too many edges and make too many queries. Dealing with this extra $\log \log n$ factor takes some extra machinery. 

\begin{lemma}[Partial Predictor]\label{lem:partial-predictor}
    Given a set of edges $F$, we write $f = |F|$ and $d = \lceil f/n \rceil$ as the average degree of the graph. Assuming that $d \geq C \log n$ for sufficiently large constant $C$, there is a polynomial-time algorithm making $O(n + n\log n/\sqrt{d})$ expected queries that returns a set $F' \subseteq F$, and makes predictions for the directions of all edges in $F \setminus F'$ such that
    \[
        \E[|F'|] \leq f/4,
    \]
    and the expected number of errors in $F \setminus F'$ is at most
    \[
    \E[w(F \setminus F')] = O(nd^{1/7}).
    \]
\end{lemma}

We make a slight pivot to an analog of the ordinary partition (\Cref{lem:ordinary-partition}) which we call the small-quota partition. Like the ordinary partition, this subroutine makes the same pair of calls to the error cover protocol, but with a different screening step and different parameters. For intuition about the parameters, an example call may have $q = \Theta(\log n)$ and $M = \Theta(D^{1/6})$, where we assume $w \leq nD^{1/7}$. This will end up using $O(n)$ queries and leave behind $O(n\log^2 n)$ errors.

\begin{lemma}[Small-Quota Partition]\label{lem:sparse-partition}
    Given a bipartite graph $G = (L,R,H)$ with maximum degree at most $D$ and $|L|,|R| \leq 2n$, predicted edge directions $P$ going from left to right, $w$ incorrect predictions, and integer parameters $q,M$ with $1 \leq q \leq M$. Suppose $CM^2 \log n \leq D \leq n$ for a sufficiently large constant $C$. There is a polynomial-time algorithm we refer to as a \emph{small-quota partition} that returns a subset of \emph{peeled} edges $J \subseteq H$ such that
    \[
    \begin{aligned}
        \E[|J|] &\leq \frac{nD}{16q} + O(nq + M^2w\log n), \\
        \E[w(H \setminus J)] &\leq O\!\left(nq\log \left(\frac{w}{nq}\right)\right),
    \end{aligned}
    \]
    and uses at most $O(n + w/M)$ expected queries.
\end{lemma}

The final lemma we have is the dense predictor. This subroutine makes $B = \Theta(\log \log n)$ calls to the partial predictor, recursing on the peeled edges each time, then makes another $B = \Theta(\log \log n)$ calls to the small-quota partition in a refinement procedure that increases the accuracy of the edges originally deferred by the various calls to the partial predictor. 

\begin{lemma}[Dense Predictor]\label{lem:dense-predictor}
    Given a set of edges $F$ with size $f = |F| \geq Cn\log^6n$, let $B$ be the largest power of two at most $\log \log n$. There exists a polynomial-time algorithm called the \emph{dense predictor} that returns a subset of edges $F' \subseteq F$ such that the size of $F'$ is at most
    \[
    \E[|F'|] \leq \frac{f}{2^B}, 
    \]
    the number of errors in $F \setminus F'$ is at most
    \[
    \E[w(F \setminus F')] \leq O(nB),
    \]
    and the algorithm uses at most $O(nB)$ expected queries.
\end{lemma}

Lastly, to perform generalized sorting on an input graph $G$, we make $O(\log n/\log \log n)$ calls to the dense predictor until the number of edges peeled is at most $O(n \operatorname{polylog} n)$, then we make $O(\log \log n)$ calls to bring it down to $O(n \log n)$ and query the rest. In total, all \emph{deferred} edges will have $O(n\log n)$ errors, so we can run the $\PredictionSort$ algorithm of \cite{LRSZ} to obtain the true order.
\section{Error Cover Protocol}

In this section, we describe the \emph{error cover protocol}, a more generalized version of the error-isolation protocol from \cite{KPS}, along with some improvements that help cut down the number of queries required. 

Before we describe the algorithm, we will first assume that we are given a bipartite graph with predictions on edges such that all predictions go from left to right. To explain why we can assume this, we define the \emph{canonical bipartite representation} of a graph $G$ as the following.

For a graph $G$ with predictions $P$ on $n$ vertices and $m$ edges, we make two copies of every vertex $v$ and call them $v_L$ and $v_R$. Then for every edge predicted from $u$ to $v$, we put an edge from $u_L$ to $v_R$. Lastly, for some parameter $D \geq m/n$ (generally we just pick $D = \lceil m/n \rceil$), we split any vertex that has degree greater than $D$ into $\lceil \deg(v)/D \rceil$ copies and distribute the edges among them. We refer to this new graph as the \emph{canonical bipartite representation} of $G$. 

\begin{claim}\label{claim:bipartite-representation}
    For a graph on $n$ vertices and $m$ edges with parameter $D \geq m/n$. The \enquote{canonical bipartite representation} of $G$ has the following properties.
    \begin{enumerate}
        \item The graph has maximum degree at most $D$.
        \item All predicted directions are from left to right.
        \item There are at most $2n$ left vertices and $2n$ right vertices.
    \end{enumerate}
\end{claim}

\begin{proof}
    The first two items follow from the construction. The third comes from the fact that we start with $n$ vertices on each side, and each new vertex copy is made for each of the $D$ edges adjacent to it. Thus the number of new copies on each side is at most $m/D \leq n$ for a total of $2n$ per side.
\end{proof}

First we define some terms and notation. For a given prediction, an edge is \emph{good} if its true direction matches its predicted direction. Otherwise, we call it \emph{bad}. We use $w$ to represent the number of \emph{bad} edges in a prediction. For a vertex $v$ or set of edges $F$, $w(v)$ is the number of bad edges adjacent to $v$, and $w(F)$ is the number of bad edges among edges in $F$. We also use $w_{\mathsf{elig}}$ to represent only errors adjacent to eligible vertices. 

We now proceed with the proof and description of the error cover protocol (\Cref{lem:error-cover-main}).

\begin{proof}[Proof of \Cref{lem:error-cover-main}]
    We are given a bipartite graph $(L,R,H)$ with $|L|,|R| \leq 2n$, edge predictions $P$ containing $w$ errors, and all predictions going from left to right. All vertices have maximum degree $D$. We also have a set of \emph{eligible} right vertices $\elig \subseteq R$ which we can determine lazily by calling \Cref{lem:eligible} at runtime, and we have three parameters $t, s, p$ with $0 \leq w(v) \leq s \leq t \leq D$ for all $v \in \elig$ and $1/n \leq p \leq 1$.

    We start by giving the steps of the algorithm.

\begin{steps}
    \item Pad the left side to $2n$ vertices, and pad the left adjacency list to $D$ entries per vertex. Then, make $\lceil2np \rceil$ random samples from this left adjacency list with replacement. Query all real sampled edges and, if it is found to be a \emph{bad} edge with an \emph{eligible right vertex}, we call that edge a \emph{witness}. Let $C$ be the set of distinct right endpoints of all witnesses; call this the set of \emph{candidates}.\label{step:init-sample}
    \item Query all cross edges between the sets of distinct left and right endpoints of witnesses (the right endpoints are precisely the set of \emph{candidates} $C$).\label{step:cross-query}
    \item For any pair of vertices $x, y \in C$ on the right and vertex $u$ on the left, if $(u,x)$ is a witness (hence a \emph{bad} edge) and $(u,y)$ is a certified good edge, add an arrow from $x \to y$ as $u$ certifies that $x \prec u \prec y$. 
    \item \emph{First pass}. Mark every left vertex as \emph{untouched} and process the candidates $C$ in topological order of the arrows from the previous step, breaking ties by fixed vertex IDs. For a candidate $x$, if it has at most $2t$ untouched neighbors, we skip it. Otherwise, we add $x$ to a set $S$, query all untouched neighbors, and mark each good neighbor as \emph{touched}. \label{step:first-pass}
    \item Next, we wish to give a canonical ordering to the vertices in $S$, so we reset each left vertex to be \emph{untouched} and initialize an empty set $A$ which we will build until we have $A = S$. At any point in this process a candidate $x \in C$ is \emph{active} if $x \notin A$ and $x$ has more than $2t$ untouched neighbors.
    \item \emph{Second pass}. Choose the vertex $y \in S \setminus A$ with the smallest vertex ID that has no good neighbor carrying a witness with an active candidate. In other words, $y$ is the smallest ID vertex with the property that for any neighbor $u$ along a good edge $(u,y)$, there does not exist an \emph{active} candidate $x$ where $(u,x)$ is a sampled bad edge (hence a \emph{witness}).
    \item For each such $y$, append $y$ to $A$ and touch all of its untouched good neighbors (querying if necessary). Repeat until $A = S$, and for each left vertex, store the index of the first time that vertex is touched during this step (use a value of $\infty$ for left vertices that are never touched). \label{step:second-pass}
    \item We now create two sets of edges $\jstar$ and $\jquota$. Let $\jstar$ be all edges adjacent to vertices in $S$, and let $\jquota$ be the union over all right vertices $x \notin S$ of the edges adjacent to the $2t$ highest-ranked neighbors of $x$.
    \item We return the cover $J = \jstar \cup \jquota$.
\end{steps}

    First, we prove that $S$ is small and that \Cref{step:second-pass} always finishes. In \Cref{step:first-pass}, we see that each vertex in $S$ has at least $2t+1$ untouched neighbors when it is selected. Furthermore, since it is eligible, we know that at most $s \leq t$ of them are bad by assumption in \Cref{lem:error-cover-main}. Thus, there are at least $t+1$ good untouched neighbors that will end up being touched upon selection. Thus, $|S| \leq 2n/(t+1)$. Each vertex in $S$ has degree at most $D$ so $|\jstar| \leq 2nD/t$ and each right vertex selects at most $2t$ edges for $\jquota$, so $|\jquota| \leq 4nt$, proving the size bound on $J$.

    To show that \Cref{step:second-pass} always finishes, fix the value of $A$ at some point in the computation. Let $y$ be the first vertex in the original selection order that is not in $A$. We prove that $y$ is a possible next addition to $A$. We require that for any neighbor $u$ along a good edge $(u,y)$, there is no active candidate $x$ where $(u,x)$ is a sampled bad edge (witness). Imagine that there was such an $x$. Then, $x \prec u \prec y$, so $x$ must have been processed before $y$ in the original selection order. There are two cases: If $x$ was selected, then $x \in A$ because $y$ is the earliest vertex in $S$ not yet in $A$, and $x$ is inactive. If $x$ was skipped, then when it was skipped it had at most $2t$ untouched neighbors, and all others are touched by some vertex in $S$ that was processed before $x$ (and $y$) in the original order. Because these vertices originally came before $y$, they must all be in $A$, so all of $x$'s neighbors that were touched before must also be touched now, meaning $x$ still has at most $2t$ untouched neighbors, and it is inactive. Since $x$ is inactive in either case, it cannot block $y$ from entering $A$. 
    
    Next, we see that every original \emph{witness} is covered. For some witness $(u,x)$, if $x \in S$, then $(u,x) \in \jstar$, so we assume $x \notin S$. At the end of both traversals, the left vertices that are touched are precisely the good neighbors of some vertex in $S$. Since $x \notin S$, we know that it was skipped, so it had at most $2t$ untouched neighbors at the time, meaning it had at most $2t$ untouched neighbors at the end of the first pass. Since the set of touched vertices is the same for the first and second passes, this is also true for the second pass. 

    Consider the first point in the second pass for which $x$ had at most $2t$ untouched neighbors. At every step prior to this one, $x$ had more than $2t$ untouched neighbors and was not in $A$, so it was \emph{active}. Since $(u,x)$ is a witness, any $y$ that would have touched $u$ would have been blocked. Thus, $u$ must still have been untouched when $x$ dropped to at most $2t$ untouched neighbors. Every touched neighbor of $x$ must have been touched earlier than every untouched neighbor of $x$ at this point. Thus, $u$ is among the $2t$ latest-touched neighbors of $x$ and $(u,x) \in \jquota$. Thus, every witness is covered. 
    
    The next goal is to bound the number of bad edges that we miss. The idea is that for any cover, if we sample a bunch of bad edges and they all land in the cover, then we can be sure that most of the bad edges are in the cover. The problem is that this logic does not follow if we create the cover based on the samples. However, for any cover fixed beforehand, if all samples land in the cover, then there will be few misses overall. Thus, if there are a relatively small total number of possible covers, then we can union bound over them to bound the expected number of misses overall. In reality, we don't fix a cover, we fix a set of information that generates a cover.

    To explain how the process works, we claim that from a specific set of at most $2|S|$ witnesses, we can recover the full cover exactly. For each $y \in S$, we store some witness adjacent to $y$. These $|S|$ witnesses can be used to easily recover the set $S$. In addition, for each $y \in S$ we store its \emph{longest active blocker} in the canonical traversal. To illustrate what this means, take some queried good edge $(u,y)$ and some queried bad edge (witness) $(u,x)$, thus $x \prec u \prec y$. During the second pass, as long as $x$ is \emph{active}, then $y$ is \emph{blocked} from entering $A$. At any point $y$ might have many blockers, but at some point it enters $A$, so all blockers will eventually become inactive. Thus, we will retain the blocker that is active the longest.

    We can see that just this information is enough to recover $J$. First, we recover $S$ by looking at the right endpoints of the first set of stored witnesses. Then, we have a last active blocker for each one (vertices in $S$ that were never blocked have no stored blocker), and we can replay the second pass by repeatedly adding the smallest ID unblocked member of $S$ that is not yet in $A$, at each point in this process the same set of left vertices will be touched as had been in the second pass, so all rankings for left vertices will be the same, and we can determine both $\jstar$ and $\jquota$. 

    Now, let $w_\mathsf{elig}$ be the number of bad edges adjacent to eligible right vertices, and let $w_\mathsf{elig}(H \setminus J)$ be the number of such edges that are not in $J$.

    Condition on the number of witnesses $W$ that appear in the original sample of $\lceil2np \rceil$ edges. The key idea is that \emph{before the sampling} we fix a set of up to $2|S|$ \emph{indices} from $1$ to $W$, along with a \emph{role} for each which states whether the witness represents a vertex in $S$, represents a blocker, both, or neither. Since $2|S| \leq 4n/t$, we can just always keep exactly $4n/t$ indices since we have a role for \enquote{neither}. With this information, the creation of the cover is dependent only on the sampled witnesses occurring at those positions, and is independent of the others. Conditioned on the value of $W$, each of these witnesses is a uniformly random one of the $w_\mathsf{elig}$ bad edges. Suppose that $W \geq 8n/t$. Then since $2|S| \leq 4n/t$, more than half of the samples are independent of the cover. Fix this set of indices and reveal only those witnesses; this fixes the cover. Now assume that at least an $\epsilon$-fraction of the $w_\mathsf{elig}$ total bad edges are missed by the cover. Then, the probability that the cover contains all witnesses is at most
    \[
    (1-\epsilon)^{W-4n/t} \leq \exp(-\epsilon W/2).
    \]
    Now we union bound over all possible sets of indices and roles, of which there are at most
    \[
    \cov = 4^{4n/t}\cdot {W \choose 4n/t} \leq \left(\frac{4eW}{4n/t}\right)^{4n/t}
    \]
    Thus the probability that there exists a cover containing all witnesses and missing more than an $\epsilon$-fraction of the bad edges is at most $\cov \cdot \exp(-\epsilon W/2)$, and setting $\epsilon = (4/W)\log \cov = O((n/tW)\log (tW/n))$ gives
    \[
    \Pr \left[\frac{w_\mathsf{elig}(H \setminus J)}{w_\mathsf{elig}} > \epsilon \middle| W\right] \leq \cov \cdot \exp(-\epsilon W/2) \leq 1/\cov \leq 1/W. 
    \]
    Thus
    \begin{equation}\label{eq:cond-missed-bound}
    \E\left[\frac{w_\mathsf{elig}(H \setminus J)}{w_\mathsf{elig}} \middle| W\right] \leq \epsilon \cdot 1 +1 \cdot 1/W \leq O\!\left(\frac{n}{tW} \cdot \log \left(\frac{tW}{n}\right)\right).  
    \end{equation}
    
    Lastly, we must average over the value of $W$. It is a sum of $\lceil2np \rceil$ Bernoulli random variables, each with mean $w_\mathsf{elig}/2nD$, so its mean is $\mu = \Theta(pw_\mathsf{elig}/D)$. If $\mu < 16n/t$ then $w_\mathsf{elig}(H\setminus J) \leq w_\mathsf{elig} \leq O(nD/tp)$, which is within the required bound for \Cref{lem:error-cover-main}. Otherwise, $\mu \geq 16n/t$. Thus, by Chernoff, it is very unlikely that $W < \mu/2$, and this event contributes at most $w_\mathsf{elig}e^{-\mu/8} = O(D/p)$ to $\E[w_\mathsf{elig}(H\setminus J)]$ (since $\mu e^{-\mu/8}$ is bounded by a constant). However, when $W \geq \mu/2 \geq 8n/t$, we have \Cref{eq:cond-missed-bound}, so
    \[
    \E\left[w_\mathsf{elig}(H\setminus J)\middle| W \right] \leq O\!\left(\frac{nw_\mathsf{elig}}{tW} \cdot \log \left(\frac{tW}{n}\right)\right). 
    \]
    However, this function is decreasing for $W \geq \mu/2$, so we can upper-bound by substituting $W = \mu/2 = \Theta(pw_\mathsf{elig}/D)$ to get
    \[
    \E\left[w_\mathsf{elig}(H\setminus J)\right] \leq O\!\left(\frac{nD}{tp} \cdot \log \left(\frac{tpw_\mathsf{elig}}{nD}\right)\right).
    \]
    Giving us the desired bound on the expected number of missed errors $\E[w_\mathsf{elig}(H\setminus J)]$.

    The final necessary bound is the expected query cost. The first bound is easy, we initially sample $\lceil2np\rceil$ edges and query them, since $p \leq 1$, this is just $O(n)$.
    
    Next, we bound the number of queries in \Cref{step:cross-query}. We list the individual $\lceil2np\rceil$ samples in \Cref{step:init-sample} with indices from $1$ to $\lceil2np\rceil$. Then, for each cross edge $(u,v)$ queried in \Cref{step:cross-query}, there is a unique first sample index $i$ where $u$ became the left vertex of a witness, and a unique first sample index $j$ where $v$ became the right vertex of a witness. Furthermore, $i  \neq j$ because then the edge would have been queried in \Cref{step:init-sample}. Since they are distinct, the probability that sample $i$ hits a bad edge adjacent to $u$ is at most $w(u)/2nD$, likewise for $j$ and $v$. For a given pair $i \neq j$, these events are independent. We can then union bound over the $\lceil 2np \rceil^2 \leq (3np)^2$ combinations for $i$ and $j$ to see that
    \[
    \Pr((u,v) \text{ queried in \Cref{step:cross-query}}) \leq (3np)^2\cdot \frac{w(u)}{2nD}\cdot \frac{w(v)}{2nD} \leq O \! \left( \frac{p^2}{D^2} \cdot w(u)\cdot w(v) \right).
    \]
    Summing over all edges and then splitting that sum over left vertices gives that the expected number of cross queries is at most
    \[
    \begin{aligned}
        O \! \left(\frac{p^2}{D^2}\sum_{(u,v) \in H, v \in \elig} w(u) \cdot w(v)\right) &\leq O \! \left(\frac{p^2}{D^2}\sum_{u \in L}\sum_{v \in N(u)\cap \elig} w(u)\cdot w(v)\right) \\
    &\leq O \! \left(\frac{p^2}{D^2}\sum_{u \in L}w(u)\cdot Ds \right) \leq O \! \left(\frac{p^2sw}{D}\right).
    \end{aligned}
    \]

    Next, we bound the number of queries in \Cref{step:first-pass} and \Cref{step:second-pass}, where we query the untouched neighbors of all vertices in $S$. We handle the good and bad queries separately. Each good query will touch a new vertex $u$ in $L$, so there are at most $O(n)$ of them. Furthermore, each eligible vertex has at most $w(v) \leq s$ bad neighbors. Since we have already bounded the size of $S$ by $|S|\leq 2n/(t+1)$, the total number of bad queries in each step is at most
    \[
    s|S| \leq \frac{2ns}{t+1} \leq O(n).
    \]

    Lastly, we also need to bound the number of queries used during tests for eligibility of vertices, which we describe below in \Cref{lem:eligible}. It is too expensive to test all right vertices. We can test for eligibility of a right vertex $v$ when we sample a bad edge $(u,v)$ during the first step of the algorithm. Since there are $w$ bad edges out of a total $2nD$ (dummy edges included) in the graph and $\lceil2np\rceil$ are sampled, the expected number of tests is at most $O(pw/D)$. Since each test makes $O((D/s)\log n)$ queries, the total expected number of queries used for testing eligibility during a single run of the Error Cover Protocol is at most 
    \[
    O\!\left( \frac{pw}{s} \log n\right).
    \]
    This brings our total query cost for a single call to the Error Cover Protocol, including the eligibility tests, to
    \[
    O\! \left(n + \frac{p^2sw}{D}+\frac{pw}{s} \log n\right).
    \]
\end{proof}

\subsection{Eligibility}

\begin{lemma}[Lazy Eligibility Test]\label{lem:eligible}
    Given a fixed bipartite graph $G = (L, R, H)$ with maximum degree $D$ and parameter $1 \leq s \leq D$. For any right vertex $x$, pad its adjacency list to $D$ entries and choose $h = \lceil c(D/s) \log n \rceil$ indices uniformly with replacement and query their edges (if they exist). Make $x$ ineligible if at least a $3s/(4D)$ fraction of samples find bad edges. For any fixed $a > 0$, choosing $c$ sufficiently large gives probability at least $1-n^{-a}$ that, if $x$ is eligible, $w(x) \leq s$, and if $x$ is ineligible $w(x) \geq s/2$.
\end{lemma}

\begin{proof}
    Let $X$ be the number of bad edges found by the sampling, and let $w(x) > s$, then $\E[X] > hs/D$. By Chernoff, the probability that the fraction of bad errors is at most $3s/(4D)$ is at most
    \[
    \Pr[X \leq 3/4 \cdot \E[X]] \leq \exp(-\E[X]/32) \leq \exp(-c\log n/32) \leq n^{-a}
    \]
    for a sufficiently large choice of $c$. Now, if $w(x) < s/2$ then $\E[X] < hs/2D$. Chernoff again gives
    \[
    \Pr[X \geq 3/4 \cdot hs/D] \leq \exp(-hs/24D) \leq n^{-a}
    \]
    again for a sufficiently large choice of $c$. We pick $a = 8$ to obtain the bounds necessary in \Cref{lem:error-cover-main}. Union bounding over $\Theta(n)$ vertices gives failure probability no more than $O(n^{-6})$. For the purpose of \Cref{lem:error-cover-main}, we assume that this eligibility condition succeeds for all vertices. We will take into account the small chance of failure in the two partition functions (\Cref{lem:ordinary-partition}, \Cref{lem:sparse-partition}).
\end{proof}

\section{A Coarse Predictor with $\epsilon$-fraction errors}

\begin{proof}[Proof of \Cref{lem:coarse-predictor}]
    We assume we are given a graph $G = (V,E)$, and a parameter $0 < \epsilon < 1$, and some edges $H \subseteq E$. Our goal is to return an ordering $\sigma$ over $V$ such that, with failure probability $O(n^{-6})$, the number of incorrectly predicted edges implied by $\sigma$ on $H$ is at most $\epsilon|H|$.

    The algorithm is simple. We query $Cn$ edges uniformly at random from $H$ for sufficiently large $C$ and take any ordering $\sigma$ of the vertices consistent with those queries. With high probability, this is enough to guarantee at most $\epsilon |H|$ errors. To do this, we use the following theorem from \cite{BEHW89} in a black-box manner.

\begin{proposition}[Consequence of Theorem A2.2 from \cite{BEHW89}]
    Let $G = (V,H)$ be an undirected graph. An \emph{orientation} of the graph is just some setting of edge directions for each edge in $H$. Let $\mathcal{P}$ be some family of orientations of $G$. Suppose that for every set of $d+1$ edges, there is some assignment to those edges that is consistent with no orientation in $\mathcal{P}$. Fix some \emph{true} orientation $P \in \mathcal{P}$ and parameters $0 <\epsilon, \delta \leq 1/2$. 

    There exists a constant $C$ such that, drawing an independent sample of edges from $H$ uniformly at random with replacement of size
    \[
    \frac{C}{\epsilon} \left( d \log \frac{1}{\epsilon} + \log \frac{1}{\delta}\right)
    \]
    and querying their true directions in $P$ implies the following. With probability $1-\delta$, every orientation in $\mathcal{P}$ consistent with every query disagrees with the true orientation $P$ on at most $\epsilon|H|$ edges.
\end{proposition}

This proposition is a consequence of \cite[Theorem~A2.2]{BEHW89}. The theorem in \cite{BEHW89} states that in a space with VC-dimension $d$, the process described above of making samples and picking any element in the space consistent with those samples will give us at most an $\epsilon$-fraction error. In our example, the space is the family of orientations, and sampling an edge reveals the true direction of that edge. In this context, the VC-dimension refers to the largest set of edges where every set of assignments of directions to those edges is consistent with at least one element of the family $\mc{P}$.

To use this to prove our theorem, we use the family of orientations that are implied by some total ordering over the vertices, and we upper-bound the VC-dimension of this family. To do this, we call a set of edges \emph{shattered} if any assignment to their directions is induced by some ordering over the vertices. This happens precisely when the set of edges contains no cycles. If there is a cycle, then no ordering over the vertices can induce the case where edges are oriented cyclically around the cycle in some direction. Thus, all \emph{shattered} sets of edges are forests and must have size at most $n-1$. This implies that the VC dimension of this family of orderings is at most $n-1$, so we can use our proposition with $d = n-1$ and $\delta = n^{-c}$. Thus, we can make $O_\epsilon(n)$ queries and obtain an ordering $\sigma$ that is wrong on at most $\epsilon|H|$ edges. 
\end{proof}
\section{Partial Predictor}

In this section, we build up to and describe our first main predictor which we call the \emph{partial predictor} (\Cref{lem:partial-predictor}). We first describe a subroutine, the ordinary partition (\Cref{lem:ordinary-partition}). 

\subsection{Ordinary Partition}

\begin{proof}[Proof of \Cref{lem:ordinary-partition}]
    We assume that we are given a bipartite graph $G = (L,R,H)$ with $|L|, |R| \leq 2n$, maximum degree $D \geq C \log n$, predicted edge directions $P$ going from left to right, $w$ incorrect predictions, and a parameter $1/n \leq p \leq 1$. Our goal is to return a set of \emph{peeled} edges $J$ of expected size at most $\E[|J|] \leq nD/32 + O(w)$ that leaves behind at most $O((n/p) \log D)$ expected errors among \emph{deferred} edges, and uses at most $O(n + p^2w + (pw/D) \log n)$ expected queries.

    First, we fix parameters $s = t = D/2^{11}$ and $k = O(1)$ sufficiently large that $\exp(-kt/(2D)) \leq t/(64D)$\footnote{$k = 2^{16}$ works.}. We then perform the following process.

    \begin{steps}
        \item For each right vertex, independently sample $k$ of its $D$ adjacent (padded) edges and query them if they are real. For each bad edge sampled, peel all edges adjacent to its right vertex from $H$ and add them to $\jscreen$. Call the remaining edges $H_{\mathsf{screen}} = H \setminus \jscreen$. \label{step:screen}
        \item On the remaining edges, run the Error Cover Protocol (\Cref{lem:error-cover-main}) with parameters $t, s$, and $p$ to obtain a cover $J_1$ of edges remaining in $H$. Call the resulting edges $H_1 = H_{\mathsf{screen}} \setminus J_1$.
        \item Flip the bipartite graph $H_1$ and the predictions of all edge directions so they are still left to right. Run the Error Cover Protocol again with parameters $t, s$, and $p$ on this flipped graph and on each query, flip the direction we see so that good edges are still left to right and bad edges are still right to left. We obtain a cover $J_2$ of $H_1$.
        \item Return the set $J = \jscreen \cup J_1 \cup J_2$.
    \end{steps}

    During \Cref{step:screen}, a right vertex $x$ has all of its edges peeled with probability at most $kw(x)/D$, so the total expected number of edges peeled is at most $kw$. Furthermore, a vertex with bad degree at least $t/2$ survives with probability at most $(1-t/(2D))^k \leq \exp(-kt/(2D)) \leq t/(64D)$ by the condition we set on the size of $k$. For a given left vertex, let $X$ be the number of neighboring right vertices with bad degree at least $t/2$ that survive. For each one, the probability of survival is at most $t/(64D)$, so $\E[X] \leq t/64$. By Chernoff, $\Pr(X \geq t/8) \leq \exp(-\Omega(t)) \leq n^{-10}$. A union bound over all vertices implies that, for each left vertex, at most $t/8$ of its neighbors have at least $t/2$ bad edges, with failure probability at most $n^{-8}$. 

    With this, we work on counting the number of errors that are left over in $H\setminus J$ after the algorithm is complete. After running the Error Cover Protocol in both directions, each of the edges left over has exactly one adjacent left vertex. We split our count into cases based on whether or not that left vertex was determined to be eligible in the second search. The claims in \Cref{lem:error-cover-main} only bound the number of left-over bad edges adjacent to eligible vertices, but we call the number of bad edges adjacent to eligible \emph{right} vertices left over by the first search $Z_1$, and the number of bad edges adjacent to eligible \emph{left} vertices left over by the second search $Z_2$. We see that $Z_2$ exactly handles the case where the left vertex is eligible, but we need to bound the number of errors adjacent to left ineligible vertices. Consider a vertex $u$ that is ineligible in the second search. Let $w_2(u)$ be the number of bad edges adjacent to $u$ at the start of the second search. By \Cref{lem:eligible}, there are at least $w_2(u) \geq s/2$ of them. By the argument above, at most $t/8=s/8$ neighbors of $u$ were ineligible in the first search. Thus, at least $s/2-s/8$ were eligible and are counted in $Z_1$. Call this number $z_1(u)$, it follows that $w_2(u)-z_1(u) \leq s/8$, so $z_1(u) \geq (3/4)\cdot w_2(u)$, meaning that $w_2(u) \leq (4/3)\cdot z_1(u)$. Summing over all ineligible left vertices shows that the number of missed errors adjacent to these vertices is at most $(4/3) \cdot Z_1$.

    Thus, we can upper-bound the total number of errors missed by
    \begin{equation}\label{eq:elig-argument}
        \E[w(H\setminus J)] \leq \frac{4}{3} \E[Z_1] + \E[Z_2] \leq O\!\left(\frac{nD}{tp}\log \left(\frac{tpw}{nD}\right)\right) \leq O\! \left( \frac{n}{p} \log \left( \frac{pw}{n} \right) \right) \leq O\! \left( \frac{n}{p} \log D\right),
    \end{equation}
    where $Z_1$ and $Z_2$ are upper-bounded by the claims in \Cref{lem:error-cover-main} and the last inequality comes from the fact that $w \leq O(nD)$ and $p \leq 1$.

    To bound the size of $J$, we see that $J_1$ and $J_2$ each have size at most $2nD/t+4nt$ from \Cref{lem:error-cover-main}, and the number of edges peeled is at most $kw$ in expectation. Thus, the expected size of $J$ is at most
    \[
    \E[|J|] \leq 4nD/t+8nt+O(w) \leq O(n) + nD/2^8 + O(w) \leq nD/32 + O(w).
    \]
    Lastly, the number of queries is at most $O(n)$ from the initial screening plus two rounds of 
    \[
    O\! \left(n + \frac{p^2sw}{D}+\frac{pw}{s} \log n\right).
    \]
    from \Cref{lem:error-cover-main}. Substituting $s = \Theta(D)$ gives at most 
    \[
    O\! \left(n + p^2w+\frac{pw}{D} \log n\right)
    \]
    expected queries. These bounds are enough to prove \Cref{lem:ordinary-partition}. However, we still must take into account the $O(n^{-6})$ chance that the eligibility tests fail in either search from \Cref{lem:eligible} as well as the $n^{-8}$ chance that our screening guarantee fails. In the case of failure, we still can peel no more than $n^2$ edges, defer no more than $n^2$ errors, and make no more than $n^2$ queries. Thus, we add only $O(n^{-4})$ to each expectation, so this contribution is negligible. 
\end{proof}

\subsection{The full partial predictor algorithm}

Next we describe the full partial predictor algorithm. This algorithm works by starting with a coarse prediction, then running the ordinary partition (\Cref{lem:ordinary-partition}) three times, recursing on the \emph{deferred} edges, and combining the \emph{peeled} outputs. Each time, the number of errors among the deferred edges decreases, so we can correspondingly increase our sampling parameter $p$. In principle, we can repeat this any constant number of times, but three is enough for the guarantees we need.\footnote{Specifically, we define a parameter $M = \Theta(d^{1/6})$ later, and we want the number of expected errors to be at most $O(nM)$, which requires at least three iterations.} 

\begin{proof}[Proof of \Cref{lem:partial-predictor}]
    We assume that we are given a set of edges $F$ where $f = |F|$ and $d = \lceil f/n \rceil$ is the average degree of the graph. We also assume $d \geq C \log n$ for sufficiently large constant $C$, and our goal is to peel a set of edges $F'$ of expected size at most $f/4$, with $O(nd^{1/7})$ expected errors among deferred edges, and using $O(n + n \log n/\sqrt{d})$ expected queries.

    The partial predictor algorithm works as follows. We initialize a sufficiently small constant $\epsilon$ that we define later.
    \begin{steps}
        \item Run the coarse predictor (\Cref{lem:coarse-predictor}) on $F$ to obtain a total order $\sigma$ and thus a set of predictions $P$ with at most $\epsilon f$ errors (with high probability).
        \item From $F$ and $P$, create the canonical bipartite graph $(L,R,H)$ with parameter $D = d$. 
        \item Run the ordinary partition (\Cref{lem:ordinary-partition}) once with parameter $p_1 = 1/\sqrt{d}$ to obtain sets $J_1$ and $H_1 = H \setminus J_1$. 
        \item Run the same partition again on $H_1$ with parameter $p_2 = 1/(d^{1/4} \log^{1/2} d)$ to obtain $J_2$ and $H_2 = H_1 \setminus J_2$.
        \item Run the same partition yet a third time on $H_2$ with parameter $p_3 = 1/(d^{1/8} \log^{3/4} d)$ to obtain a set $J_3$ and a set $H_3 = H_2 \setminus J_3$.
        \item Return the sets $F' = J_1 \cup J_2 \cup J_3$ and $F \setminus F' = H_3$.
    \end{steps}

    We see that this algorithm first runs the coarse predictor, then makes three calls to the ordinary partition (\Cref{lem:ordinary-partition}). The ordinary partition returns a \emph{peeled} set $J$ with expected size at most $nD/32 + O(w)$ and leaves a \emph{deferred} set with at most $O((n/p) \log d)$ expected errors, using at most $O(n + p^2w + pw \log n/d)$ queries. Because of this, we want to use as large a $p$ as possible to minimize the expected number of errors in our prediction while keeping the queries at roughly $O(n)$. As we keep refining the prediction, the bound we have on the expected number of errors keeps decreasing, so we can increase $p$ accordingly.

    We start with a call to the coarse predictor with parameter $\epsilon$ which returns a prediction with at most $\epsilon f \leq \epsilon nd$ errors in $O(n)$ queries. We can immediately use this to bound the expected size of $F'$ by bounding the sizes of $J_1, J_2$, and $J_3$. Each $J_i$ has $\E[|J_i|] \leq nd/32 + O(w)$. Since $w \leq \epsilon nd$ with probability $1-O(n^{-6})$, $\E[w] \leq 2\epsilon nd$, and we pick $\epsilon$ sufficiently small that $\E[|J_i|] \leq nd/16$, so $\E[|F'|] \leq 3nd/16 \leq f/4$.

    Next, we walk through the error and query guarantees for each call to the ordinary partition. After the first call with $p_1 = 1/\sqrt{d}$ and the guarantee that $w \leq O(nd)$, we have $O(n d^{1/2}\log d)$ expected errors remaining and we have used
    \[
    O\!\left(n +p^2w+\frac{pw\log n}{d}\right) \leq O \!\left(n + \frac{nd}{d} + \frac{nd \log n}{d\sqrt{d}}\right) = O \!\left( n + \frac{n \log n}{\sqrt{d}}\right)
    \]
    expected queries. 

    Next, after the second call with parameter $p_2 = 1/(d^{1/4}\log^{1/2}d)$, we have $O(nd^{1/4}\log^{3/2}d)$
    expected errors remaining and we have used
    \[
    O\! \left(n + \frac{n d^{1/2}\log d}{d^{1/2}\log d} + \frac{n d^{1/2}\log d \cdot \log n}{d\cdot d^{1/4}\log^{1/2}d} \right) \leq O \!\left(n + \frac{n \log n}{d^{1/2}}\cdot \frac{\log d}{d^{1/4}}\right) \leq O\!\left(n + \frac{n \log n}{\sqrt{d}}\right)
    \]
    expected queries.

    Lastly, after the third call with parameter $p_3 = 1/(d^{1/8} \log^{3/4} d)$, we have $O(nd^{1/8}\log^{7/4} d) \leq O(nd^{1/7})$ expected errors remaining and we have used
    \[
    O\!\left(n + \frac{nd^{1/4}\log^{3/2}d}{d^{1/4}\log^{3/2}d} + \frac{nd^{1/4}\log^{3/2}d \cdot \log n}{d \cdot d^{1/8}\log^{3/4}d} \right)\leq O \!\left(n + \frac{n \log n}{d^{1/2}} \cdot \frac{\log^{3/4}d}{d^{3/8}} \right) \leq O\! \left(n + \frac{n \log n}{\sqrt{d}}\right)
    \]
    expected queries, proving the claim. \qedhere
\end{proof}
\section{Small-Quota Partition}

We now describe and prove the necessary guarantees of the small-quota partition. 

\begin{proof}[Proof of \Cref{lem:sparse-partition}]
    We assume we are given a bipartite graph $G = (L,R,H)$ with maximum degree at most $D$ and $|L|,|R| \leq 2n$, predicted edge directions $P$ going from left to right, $w$ incorrect predictions, and integer parameters $q,M$ with $1 \leq q \leq M$. We assume that $CM^2 \log n \leq D \leq n$ for sufficiently large $C$. Our goal is to return a set of \emph{peeled} edges $J$ of expected size at most $nD/16q+O(nq+M^2w\log n)$, leaving behind at most $O(nq\log (w/nq))$ expected errors, and using at most $O(n+w/M)$ expected queries.

    The algorithm is identical to the ordinary partition (\Cref{lem:ordinary-partition}) but with different parameters and a different (and more aggressive) screening step. In addition, our parameters $s$ and $t$ are no longer $\Theta(D)$, but considerably smaller, giving the algorithm its name. Lastly, the more aggressive screening also allows us to set $p = 1$ and sample a full $\Theta(n)$ initial edges in the \emph{error cover protocol}. 

    \begin{steps}
        \item For each right vertex $v$, randomly sample a single (padded)\footnote{Like in other sampling steps, we pad the number of neighbors to size $D$ using dummy vertices.} neighbor and query the edge if it is real. If the edge we query is bad, we mark $v$ and sample an additional $k = CM^2 \log n$ padded neighbors of $v$ and mark them also. We do not query these edges.
        \item \emph{Peel} all edges adjacent to a marked vertex into a set $\jscreen$. Call the remaining edges $H_{\mathsf{screen}} = H \setminus \jscreen$. The remainder of the algorithm is identical to that of the ordinary partition (\Cref{lem:ordinary-partition}), but with different parameters. We set $t = \lfloor D/128q \rfloor$, $s = \lfloor D/256M \rfloor$, and $p = 1$.
        \item On the remaining edges, run the Error Cover Protocol (\Cref{lem:error-cover-main}) with parameters $t, s$, and $p$ to obtain a cover $J_1$ of edges remaining in $H$. Call the resulting edges $H_1 = H_{\mathsf{screen}} \setminus J_1$.
        \item Flip the bipartite graph $H_1$ and the predictions of all edge directions so they are still left to right. Run the Error Cover Protocol again with parameters $t, s$, and $p$ on this flipped graph and on each query, flip the direction we see so that good edges are still left to right and bad edges are still right to left. We obtain a cover $J_2$ of $H_1$.
        \item Return the set $J = \jscreen \cup J_1 \cup J_2$.
    \end{steps}

    We want to show that this screen gives the same guarantee as the ordinary screen, but with different parameters. We showed that, with high probability, any surviving left vertex has at most $s/8$ neighbors with at least $s/2$ adjacent bad edges. To do this, consider a right vertex $v$ with at least $s/2$ bad neighbors. We see that it is marked with probability at least $s/(2D)$. Now consider some neighbor $u$. If $v$ is marked, it marks $u$ with probability
    \[
    1-\left(1-\frac{1}{D}\right)^k \geq 1-\exp \!\left(-\frac{k}{D} \right) \geq 1-\frac{1}{1+k/D} \geq \frac{k}{2D},
    \]
    where we use the facts that $e^x \geq 1+x$ and $k \leq D$. Thus, the probability that $v$ marks $u$ is at least $sk/(4D^2)$. Now, imagine $u$ has at least $s/8$ neighbors with at least $s/2$ incident bad edges. Then the probability that it survives is at most
    \[
    \left(1-\frac{sk}{4D^2}\right)^{s/8} \leq \exp \!\left(-\frac{s^2k}{32D^2} \right) \leq \exp(-\Omega(k/M^2)) \leq \exp (-\Omega(\log n)) \leq n^{-10},
    \]
    where we substitute $s = \lfloor D/256M \rfloor$, and $k = CM^2 \log n$, choosing large enough $C$ to make the bounds hold. 

    If we union bound over all left vertices, then with probability $1-n^{-8}$ it is true that all surviving left vertices have at most $s/8$ neighbors with at least $s/2$ incident bad edges. Because of this, we borrow the same argument from \Cref{lem:ordinary-partition} and skip to its conclusion, which is the same as \Cref{eq:elig-argument}, but with different parameters. The conclusion is that the total number of errors remaining after both calls to the error cover protocol (\Cref{lem:error-cover-main}) is at most\footnote{Here, $Z_1$ and $Z_2$ are again the number of errors left behind on eligible vertices in the first and second calls, respectively.}
    \[
    \E[w(H\setminus J)] \leq \frac{4}{3} \E[Z_1] + \E[Z_2] \leq O\!\left(\frac{nD}{tp}\log \left(\frac{tpw}{nD}\right)\right) \leq O\! \left( nq \log \left( \frac{w}{nq} \right) \right).
    \]
    To bound the expected size of $J$, we see from \Cref{lem:error-cover-main} that the size of both $J_1$ and $J_2$ is at most $2nD/t+4nt$. In addition, during the screening step, for each right vertex $v$ we make a single query that is bad with probability $w(v)/D$. If this is the case, we mark an additional $O(M^2\log n)$ vertices, and each one will peel at most $O(D)$ edges. Summing over $v$, the total expected size of $\jscreen$ is at most 
    \[
    \E[|\jscreen|]\leq O \! \left(\frac{w}{D}\cdot M^2 \log n \cdot D\right) \leq O(wM^2 \log n).
    \]
    Combining these bounds for $J_1, J_2$, and $\jscreen$ and substituting $t = \lfloor D/128q \rfloor$ gives
    \[
    \E[|J|] \leq 4nD/t+8nt+O(wM^2 \log n) \leq O(nq) + \frac{nD}{16q}+O(wM^2 \log n).
    \]
    This matches the statement of \Cref{lem:sparse-partition}.

    To bound the expected number of queries used, the screening process uses at most $O(n)$ queries, and the rest of the algorithm uses two rounds of
    \[
    O\! \left(n + \frac{p^2sw}{D}+\frac{pw}{s} \log n\right).
    \]
    Substituting $p = 1$ and $s = \lfloor D/256M \rfloor$ gives
    \[
    O\! \left(n + \frac{w}{M}+\frac{wM}{D} \log n\right) \leq O(n+w/M)
    \]
    since $D \geq CM^2 \log n$. These bounds are enough to prove \Cref{lem:sparse-partition}. However, like the ordinary partition, we must take into account the probability of the eligibility test or the screening failing, which are no more than $O(n^{-6})$ and $n^{-8}$ respectively. In the case of failure, we still can peel no more than $n^2$ edges, defer no more than $n^2$ errors, and make no more than $n^2$ queries. Thus, we add only $O(n^{-4})$ to each expectation, so again, this contribution is negligible. 
\end{proof}
\section{Dense Predictor}

The last subroutine we describe is the dense predictor. This algorithm works by making $O(\log \log n)$ calls to the partial predictor (\Cref{lem:partial-predictor}), then refines the predictions on the deferred edges by making another $O(\log \log n)$ calls to the small-quota partition. 

\begin{proof}
    We assume we are given a set of edges $F$ with size $f = |F| \geq Cn\log^6n$. Let $B$ be the largest power of two at most $\log \log n$. Our goal is to peel a subset of edges $F'$ of expected size at most $f/2^B$, leaving behind at most $O(nB)$ errors among deferred edges, and using at most $O(nB)$ expected queries.

    We begin by setting the value $d = \lceil f/n\rceil$, and give the steps of the algorithm. We assume the existence of a $\Refine$ function which we define after.
    
    \begin{steps}
        \item Start by calling the partial predictor (\Cref{lem:partial-predictor}) on our set of edges $F$ and receiving a set of \emph{peeled} edges $H$ and a set of predictions for each of $F \setminus H$. \label{step:partial-init}
        \item Repeat \Cref{step:partial-init} a total of up to $B$ times, each time, input the set of \emph{peeled} edges $H$ back into the algorithm. Stop if $|H| \leq n\sqrt{d}$.
        \item After repeating $B$ times or terminating, call $\Refine(F \setminus H,B)$ with an overall stopping parameter of $D_0 = C_0\sqrt{d}$. This will return an additional set of peeled edges $I'$ as well as predictions on the remaining edges, which are the same as they were originally.
        \item Return the \emph{peeled} set $F' = H \cup I'$ and the predictions on the \emph{deferred} set $F \setminus F'$.
    \end{steps}

    We now define the $\Refine$ function which takes in an input set of edges $I$ with predictions $P$, a parameter $b$, and an overall stopping parameter $D_0 = C_0\sqrt{d}$. The function returns a set of \emph{peeled} edges $I'$ and defers the rest $I \setminus I'$ with their predictions given by $P$.

    \begin{steps}
        \item If $b = 1$, we defer all edges with their predictions and return $I' = \emptyset$. If not, set $D = \lceil |I|/n \rceil$ and if $D < D_0$, peel all edges and return $I' = I$.
        \item In the general case, build the \emph{canonical bipartite representation} of $I$ with parameter $D$ and run the small-quota partition \Cref{lem:sparse-partition} on this graph with parameters $D$, $q = 2^b$ and $M = \lceil d^{1/6}\rceil$. This will return a set of \emph{peeled} edges $J$ and a set of \emph{deferred} edges $U = I \setminus J$. \label{step:refinement-2}
        \item Run $\Refine$ on the \emph{deferred} edges, then run it again on the edges that the first call peeled. In other words, run $\Refine(U,b/2)$ to receive a set of peeled edges $J_1$, then run $\Refine(J_1,b/2)$ to receive a set of peeled edges $J_2$. 
        \item Return the \emph{peeled} edges $J \cup J_2$ (not $J_1$ because we called $\Refine$ on that) and return the predictions on the rest from $P$.
    \end{steps}

    First, we examine the initial $B$ calls to the partial predictor. At call $i$, we return a \emph{peeled} set which we call $H_i$, and by \Cref{lem:partial-predictor}, each time the size drops by a factor of $4$, unless we terminate in the case where $|H_i| \leq n\sqrt{d}$. Thus, we can be sure that
    \[
    \E[|H_{i+1}|] \leq \E[|H_i|]/4 + n \sqrt{d}.
    \]
    Evaluating this over all $B$ steps gives
    \begin{equation}\label{eq:h-size-bound}
        \E[|H|] \leq \frac{f}{4^B} + O(n \sqrt{d}) \leq \frac{f}{4^B} + O \!\left(\frac{f}{\sqrt{d}} \right)\leq \frac{f}{4^B} + O \!\left(\frac{f}{\log^3 n} \right) \leq \frac{2f}{4^B},
    \end{equation}
    where we use the facts that $f = \Theta(nd)$, $d = \Omega(\log^6n)$, and $4^B \leq \log^2 n$. Next, the query cost and number of errors guaranteed by \Cref{lem:partial-predictor} are dependent on $d_H = \lceil|H|/n\rceil$, which we note is at least $\Omega(n\sqrt{d}/n) = \Omega(\log ^3 n)$. Thus, the expected number of queries for each call is at most
    \[
    O \! \left(n + \frac{n \log n}{\sqrt{d_H}} \right) \leq O \! \left(n + \frac{n \log n}{\log^{3/2} n} \right) \leq O(n).
    \]
    Over $B$ calls this is at most $O(n \log \log n)$. Lastly, each set of \emph{deferred} edges has at most $O(nd_H^{1/7}) \leq O(nd^{1/7})$ errors, and these sets are all disjoint and make up $F \setminus H$. Since there are at most $B$ of them, the total number of expected errors is at most $O(nBd^{1/7}) \leq o(nd^{1/6}) \leq o(nM)$, for the value of $M = \lceil d^{1/6} \rceil$ set in \Cref{step:refinement-2}.

    For the refinement step, we assume we are given a set of edges $I$ with predictions that are wrong at most $\E[w(I)] \leq O(nM)$ times in expectation, and a parameter $b$. We first count the query cost over all recursive calls to $\Refine$. Each call makes no queries directly, but calls the small-quota partition (\Cref{lem:sparse-partition}) once, which uses $O(n + w(I)/M)$ expected queries. From the bound on $w(I)$, this is $O(n)$ per call. In addition, there are at most $2B$ calls in total since each level cuts the parameter $b$ in half, but makes two calls each. Thus, $b=1$ is called at most $B$ times, $b=2$ is called at most $B/2$ times, and this is a geometric sum upper-bounded by $2B$. Thus, the refinement step makes at most $O(nB) = O(n \log \log n)$ expected queries overall. 

    Next, we want to bound the number of total errors among deferred edges. Since we only defer when we reach $b=1$, it suffices to prove that each time we call $\Refine$ with $b=1$, the input only has $O(n)$ expected mistakes. This is because there are at most $B$ such calls. In particular, for a call to refine (except the first) with input $I$, and parameter $b$ with corresponding $q = 2^b$, and some constant $C_r$, 
    \begin{equation}\label{eq:refine-err-target}
        \E[w(I)] \leq C_rnq^6.
    \end{equation}

    At the first call to $\Refine$, $\log n < q^2 = 2^{2B}$ and there are at most $n^2$ mistakes. Thus, the small-quota partition will return a prediction with at most $O(nq\log n) = O(nq^3)$ expected errors. Each child of the root has $q_1 = 2^{B/2} = \sqrt{q}$ and $q_1^6 = q^3$. Thus, since the deferred edges from the small-quota partition are passed into the input of the first child, and a subset is passed into the second, both calls receive an input with at most $O(nq_1^6) = O(nq^3)$ expected errors, which proves \Cref{eq:refine-err-target} for the two children of the root and with sufficiently large $C_r$.

    Now, assume that \Cref{eq:refine-err-target} holds for layer $q_i = 2^{b_i}$, and $\E[w(I)] \leq C_rnq_i^6$. Then, the small-quota partition will return a set of deferred edges with at most
    \[
    \E[w(U)] \leq O \!\left(nq_i \log \! \left(\frac{\E[w(I)]}{nq_i} \right) \right) \leq C'nq_i \log \! \left( \frac{\E[w(I)]}{nq_i} \right) \leq C'nq_i \log (C_rq_i^5) \leq C_rnq_i^3.
    \]
    The above calculation uses the fact that $\E[\log x] \leq \log(\E[x])$, and assumes $C_r$ is large enough with respect to $C'$ that $C'\log (C_rq_i^5) \leq C_rq_i^2$ for all $q_i \geq 4$. It follows that $\E[w(U)] \leq C_rnq_{i+1}^6$. Thus, since $q_i = 4$ on the second-last layer where $b_i=2$, then \Cref{eq:refine-err-target} holds for all calls to $\Refine$ except the first.

    When $b = 1$ and $q = 2$, the expected number of mistakes is at most $2^6C_rn =O(n)$, and there are $B$ such calls, giving a total of $O(nB)$ expected mistakes. Since these are the only mistakes we commit to, this suffices to show the $O(nB)$ bound on the expected number of mistakes.
    
    We have proven both the expected query and error bounds for \Cref{lem:dense-predictor}, so all that remains is to bound the number of extra edges peeled during refinement.

    Again, we consider a call to $\Refine$ on input $I,b$. We first call the small-quota partition (\Cref{lem:sparse-partition}) which, for a given $I$ gives us a set $J$ with
    \[
    \E[|J| \mid I] \leq \frac{nD}{16q} + O(nq + M^2w(I)\log n) \leq \frac{|I|}{8q} + O(n\sqrt{d} + M^2w(I) \log n).
    \]
    The value of $D$ comes from $D = \lceil|I|/n \rceil$, and we use the fact that $q = 2^b \leq \log n < \sqrt{d}$. Of course, this is the case where $D \geq D_0$ and we do not peel everything immediately. In the case where $D < D_0$, $|I| \leq O(n\sqrt{d})$ anyways, so the claim is true regardless. Fix a constant $C_J$ such that
    \[
    \E[|J|\mid I] \leq \frac{|I|}{8q} + C_J(n\sqrt{d} + M^2w(I) \log n).
    \]
    Taking expectation over $I$ gives
    \begin{equation}\label{eq:refine-j-size}
        \E[|J|] \leq \frac{\E[|I|]}{8q} + C_J(n\sqrt{d} + M^2\E[w(I)] \log n) \leq \frac{\E[|I|]}{8q} + 3C_Jn\sqrt{d} \log n,
    \end{equation}
    where the last inequality uses the fact that $\E[w(I)] \leq nM$ and $M^3 \leq 2\sqrt{d}$.

    Next, we prove that
    \begin{equation}\label{eq:refine-size-target}
        \E[|J \cup J_2|] \leq \frac{\E[|I|]}{2 \cdot 2^b} + (2b-1)\cdot 3C_Jn\sqrt{d} \log n.
    \end{equation}

    To prove this, we use induction. At $b = 1$, we return the empty set, so this is trivial. By induction, we have the following two inequalities for the sizes of $J_1$ and $J_2$. 
    \[
    \begin{aligned}
        \E[|J_1|] &\leq \frac{\E[|U|]}{2 \cdot 2^{b/2}} + (2(b/2)-1)\cdot 3C_Jn\sqrt{d} \log n, \\
        \E[|J_2|] &\leq \frac{\E[|J_1|]}{2 \cdot 2^{b/2}} + (2(b/2)-1)\cdot 3C_Jn\sqrt{d} \log n.
    \end{aligned}
    \]
    Substituting the first inequality into the second gives
    \[
        \E[|J_2|] \leq \frac{\E[|U|]}{4\cdot 2^b} + \frac{b-1}{2\cdot 2^{b/2}}\cdot 3C_Jn\sqrt{d} \log n + (b-1)\cdot 3C_Jn\sqrt{d} \log n \leq \frac{\E[|U|]}{4q} + (2b-2)\cdot 3C_Jn\sqrt{d} \log n.
    \]
    Adding this back to \Cref{eq:refine-j-size} gives
    \[
        \E[|J \cup J_2|] \leq \frac{\E[|I|]}{8q} + 3C_Jn\sqrt{d} \log n + \frac{\E[|U|]}{4q} + (2b-2)\cdot 3C_Jn\sqrt{d} \log n \leq \frac{\E[|I|]}{2 \cdot 2^b} + (2b-1)\cdot 3C_Jn\sqrt{d} \log n.
    \]
    At the first call, we use the fact that $(1/2)\log\log n <  B \leq \log \log n$ to bound the expected number of edges peeled overall.
    \[
        \E[|I'|] \leq \frac{\E[|I|]}{2 \cdot 2^B} + (2B-1)\cdot 3C_Jn\sqrt{d} \log n \leq \frac{f}{2 \cdot 2^B} + O \! \left( \log \log n \cdot \frac{f \log n}{\sqrt{d}}\right).
    \]
    Thus, since $\sqrt{d} \geq \Omega(\log^3 n)$ and $2^B \leq \log n$, this is at most
    \[
        \E[|I'|] \leq \frac{f}{2 \cdot 2^B} + O\!\left(\frac{f}{\log^{3/2-o(1)} n}\right).
    \]
    Lastly, adding back the peeled edges from $H$ in \Cref{eq:h-size-bound} gives
    \[
        \E[|F'|] \leq \frac{2f}{4^B} + \frac{f}{2 \cdot 2^B} + O\!\left(\frac{f}{\log^{3/2-o(1)} n}\right) \leq \frac{f}{2^B}. \qedhere
    \]
\end{proof}
\section{Final Algorithm}

\begin{proof}[Proof of \Cref{thm:main}]
    We give the full algorithm and prove that we can solve generalized sorting in $O(n \log n)$ expected queries and polynomial time. 

    We assume that we are given a graph $G = (V,E)$ with $n$ vertices and the goal is to find the true order of the vertices.

    Let $B$ be the largest power of two that is at most $\log \log n$, and let $C_d$ and $C_p$ be the constants assumed by the dense predictor (\Cref{lem:dense-predictor}) and partial predictor (\Cref{lem:partial-predictor}), respectively, lower-bounding the size of $d$ in the input graph.
    
    \begin{steps}
        \item Initially, set $F = E$. While $\lceil|F|/n\rceil \geq C_d\log^6n$, run the dense predictor on $F$, obtaining a set $F'$ and predictions for directions in $F \setminus F'$. Record these predictions, then set $F \gets F'$ and repeat.
        \item Next, while $\lceil|F|/n\rceil \geq C_p\log n$, run the partial predictor on $F$, obtaining a set $F'$ and predictions for directions in $F \setminus F'$. Record these predictions, then set $F \gets F'$ and repeat.
        \item On the remaining edges in $F$, query them all directly. This gives us a predicted direction for all edges in $E$.
        \item We run the prediction sort algorithm of \cite{LRSZ} on these predictions, giving us the final true order of $V$.
    \end{steps}

    From \Cref{lem:dense-predictor}, each call to the dense lemma reduces the expected size of $F$ by a factor of $1/2^B$, and uses $O(nB)$ expected queries and makes $O(nB)$ expected mistakes. Thus, the expected number of calls to the dense predictor is at most\footnote{Here and in the following argument we gloss over why we can assume that expected size decreases geometrically. The idea is that the size reduces by a factor of $2/2^B$ with probability at least $1/2$ by Markov's inequality, so even if this fails, it will succeed after $O(1)$ rounds in expectation.} 
    \[
    O\!\left(\log_{2^B} n\right) = O \!\left( \frac{\log n}{\log \log n}\right).
    \]
    Thus, over all calls, the algorithm will make $O(n \log n)$ expected mistakes and use $O(n \log n)$ expected queries.

    Next, from \Cref{lem:partial-predictor}, each call to the partial predictor reduces the expected size of $F$ by a factor of $1/4$. Thus, the expected number of calls to the partial predictor is at most
    \[
    O \! \left(\log (\log^6n)\right) = O(\log \log n).
    \]
    Furthermore, because $\Omega(\log n) \leq d \leq O(\log^6 n)$ at this point, each such call uses at most 
    \[
    O \! \left(n+\frac{n \log n}{\sqrt{\log n}}\right) = O(n\sqrt{\log n})
    \]
    expected queries and makes $O(n \log^{6/7}n)$ expected mistakes. Over $O(\log \log n)$ calls these are both at most $O(n \log n)$.

    Lastly, we have $O(n \log n)$ edges remaining which we query for their true direction. This gives us a prediction with $O(n \log n)$ expected mistakes found in $O(n \log n)$ expected queries. Running prediction sort uses $O(n \log n + w)$ expected queries and gives us the desired bound, proving \Cref{thm:main}. In addition, our algorithm and all methods therein run in polynomial time. 
\end{proof}

\section{AI Disclosure}

\paragraph{AI use.} While the authors designed the overall approach behind their earlier result of \cite{BF26} without AI, the present result was primarily obtained using GPT-6-Astra and GPT-6.2-Astra. With the goal of achieving the optimal query bound, we obtained an exponential-time algorithm using $O(n \log^3 n)$ queries on November 10. Later on the same day, we obtained a polynomial-time algorithm using $O(n \log^2 n)$ queries. Progress then slowed, but after several more rounds of prompting, we obtained a polynomial-time algorithm achieving the optimal bound of $O(n \log n)$ queries on November 29. We then devoted considerable effort to understanding and simplifying the argument. Our goal in writing this paper was to present a proof that human readers could readily follow and verify. With the exception of the figures, this paper contains no AI-generated text.

\paragraph{Independent work.} 
After the $\widetilde{O}(n\sqrt{n})$ bound was broken recently by \cite{BF26,KPS}, several other groups have obtained improvements on generalized sorting using AI. See \cite{Mumey26,DM26v1,DM26v2,CGHM26}.

\clearpage

\printbibliography

\end{document}